\documentclass[aps,prd,10pt,showpacs,amsmath,twocolumn,floatfix,amssymb,nofootinbib,longbibliography]{revtex4-2}
\usepackage{graphicx}
\usepackage{comment}
\usepackage[usenames]{color}
\usepackage{bm}
\usepackage{ifpdf}
\usepackage{floatrow}
\usepackage{makecell}
\usepackage{caption}
\usepackage{stackrel}
\usepackage{subcaption}
\usepackage{enumitem}

\usepackage[normalem]{ulem}
\usepackage[dvipsnames]{xcolor}
\usepackage[utf8]{inputenc}
\usepackage{hyperref}
\hypersetup{
  pdfnewwindow=true,      
  colorlinks=true,        
  linkcolor=PineGreen,    
  citecolor=PineGreen,    
  filecolor=PineGreen,    
  urlcolor=PineGreen      
}
\newcommand{\be}{\begin{eqnarray}}
\newcommand{\ee}{\end{eqnarray}}

\begin{document}

\title{Bound states, resonances and scattering phase shifts in real-time quantum simulations}

\author{Peng~Guo}
\email{peng.guo@dsu.edu}
\affiliation{College of Arts and Sciences,  Dakota State University, Madison, SD 57042, USA}

\author{Anto~Shibu}
\email{anto.shibu@trojans.dsu.edu}
\affiliation{College of Arts and Sciences,  Dakota State University, Madison, SD 57042, USA}  
    
\date{\today}

\begin{abstract}
In  the present work, we explore the cost and feasibility  of extracting bound states, resonances and scattering phase shifts in real-time quantum simulations from the integrated correlation function approach.   A   $1+1$D fermion field theory model is adopted to simulate the bound state and resonance effects.       Numerical techniques  for extracting scattering phase shifts, bound  states and resonance peaks from integrated correlation functions are discussed. The  synthetic real-time quantum simulation data   used for numerical analysis are generated on classical computers with  built-in $2\%$    random  noise.  
\end{abstract}

\maketitle

\section{Introduction}\label{sec:intro}

Bound states, resonances and particle scattering   play a crucial role in many areas of modern physics  ranging from   nuclear physics and astrophysics  to quantum chemistry and   material sciences.   The determination of bound states, resonances and scattering phase shifts  from the non-perturbative first principle calculation of    quantum chromodynamics (QCD)   has been one of  the major tasks  in nuclear physics, and    remains a challenging problem even today due to  its extreme computational  demands. Classical simulations based on stochastic Monte Carlo sampling method face a number of computational challenges, such as critical slowing down \cite{SCHAEFER201193},  sign problems   \cite{PhysRevB.41.9301,deForcrand:2009zkb}, and signal-to-noise ratio issues \cite{lepage1989analysis,Drischler:2019xuo}.  Quantum computing has emerged as a promising alternative for overcoming some of the limitations of classical simulations.   Much progress has been made recently toward quantum simulation of few-particle scattering on quantum computers.   Recently  proposed approaches  include  (1)  the  L\"uscher formula  based approach  \cite{PhysRevC.109.064623,PhysRevC.110.054604};  (2) time delay  measurements with a wave packet \cite{PhysRevD.104.054507};      (3)   real-time estimators for scattering
observables (RESOs) approach \cite{Briceno:2020rar,Briceno:2023xcm,Burbano:2026hom}; (4) the integrated correlation function (ICF) approach \cite{Guo:2025vgk,Guo:2026qkx,Guo:2026nuc}; and (5) many other interesting ideas, e.g.  \cite{Gustafson:2020yfe,q36d-w649,Mussardo2024}.

The goal of the present work is to extend  the  integrated correlation function (ICF) approach \cite{Guo:2023ecc,Guo:2024zal,Guo:2024pvt,Guo:2025ngh,Guo:2025lmd} to include bound states and resonance effects  in quantum simulation. We aim to explore the cost and feasibility of extracting bound states, resonance peaks and scattering phase shifts from the ICF approach in real-time quantum simulations. A simple contact interaction non-relativistic fermion field theory model is adopted in this work, and the coupling strength is tuned to be attractive, so the model produces a single bound state located below  the two-fermion threshold.  The resonance effect is simulated by coupling the channel-2 bound state  with two fermions in   channel-1, which has a lower threshold; hence, the bound state is turned into a resonance peak  in channel-1. The bound state energy and scattering phase shift are computed from synthetic noisy real-time quantum simulation data. We show that  the bound state energy level and scattering phase shift can be extracted reliably, but the cost of quantum simulation is high.

The paper is organized as follows. First, the non-relativistic fermion field theory model setup,  a brief summary of integrated correlation function formalism and  the description of extracting bound state energy and scattering phase shift from synthetic quantum simulation data  are outlined in Sec.~\ref{sec:boundstates}.  The extension of  the fermion field theory model  to a coupled-channel model to simulate the resonance effect is presented in Sec.~\ref{sec:resonances}.  The summary and outlook  are given in Sec.~\ref{sec:summary}.

\section{Extracting bound states and scattering phase shifts in real-time quantum simulations}\label{sec:boundstates}

In this section,  a single-channel non-relativistic fermion field theory model with an attractive contact interaction is used to simulate the bound state effect. The strategies  for extracting the bound state energy and scattering phase shift from the integrated correlation function will be described below, and the cost and momentum cutoff dependence will be discussed.

\subsection{The model setup and a short summary of the integrated correlation function approach}

We adopt a simple $1+1$  dimensional  non-relativistic field theory model  of spin-1/2 fermions  interacting via a contact interaction potential in a periodic box  of size $L$.   The    Hamiltonian operator of the   fermions system is given in   Refs.~\cite{Guo:2023ecc,Guo:2025vgk} by
\begin{align}
\hat{H} &=\sum_{\sigma = \uparrow, \downarrow } \int_{-\frac{L}{2}}^{\frac{L}{2}} d x \hat{\psi}^\dag_{\sigma} (x) \left ( - \frac{1}{2m} \frac{d^2}{d x^2 }  \right ) \hat{\psi}_{\sigma} (x)   \nonumber \\
&  +  V_0 \int_{-\frac{L}{2}}^{\frac{L}{2}} d x    \hat{\psi}^\dag_{\uparrow} (x) \hat{\psi}^\dag_{\downarrow} (x)  \hat{\psi}_{\downarrow} (x) \hat{\psi}_{\uparrow} (x), \label{eq:Hdef}
\end{align}
where $\sigma= \uparrow, \downarrow $ and $m$ refer to the fermion polarizations and mass respectively, and $ \hat{\psi}_{\sigma} (x) $ stands for the fermion field operator.   The fermion field operator satisfies the periodic boundary condition
\begin{equation}
\hat{\psi}_{\sigma} (x + L) = \hat{\psi}_{\sigma} (x) . \label{eq:PBC}
\end{equation}

Expanding the fermion field operators in terms of  creation and annihilation operators in plane wave basis that  satisfies the periodic boundary condition in Eq.(\ref{eq:PBC}), such as
\begin{equation}
\hat{\psi}_{\sigma} (x) = \sum_{k = \frac{2\pi n}{L}, n \in \mathbb{Z}}   \frac{1}{\sqrt{L}} e^{i k x}  \hat{a}_{k, \sigma}, 
\end{equation}
where $\hat{a}_{k, \sigma} (\hat{a}^\dag_{k, \sigma})$   refer the annihilation (creation) operators for a single fermion state that   satisfy 
\begin{align}
& \{ \hat{a}_{k, \sigma }  ,  \hat{a}^\dag_{k', \sigma' }   \} =\delta_{k, k'} \delta_{\sigma, \sigma'} ,  \nonumber \\
&   \{ \hat{a}^\dag_{k, \sigma}  ,  \hat{a}^\dag_{k', \sigma'}   \} = \{ \hat{a}_{k, \sigma}  ,  \hat{a}_{k', \sigma'}   \} = 0 ,
\end{align}
the second quantization representation of the Hamiltonian operator can be obtained:
\begin{align}
& \hat{H}  = \sum_{  k, \sigma}   \epsilon^{(0)}_k  \hat{a}^\dag_{ k, \sigma}  \hat{a}_{ k,\sigma}   \nonumber \\
& +   \frac{V_0}{ L}   \sum_{k_1, k_2, k'_1 , k'_2}   \delta_{k'_1+k'_2, k_1 + k_2}  \hat{a}^\dag_{ k_1, \uparrow}  \hat{a}^\dag_{k_2,\downarrow}  \hat{a}_{k'_2,\downarrow }  \hat{a}_{ k'_1,\uparrow} , \label{eq:Hsqtdef}
\end{align}
where   the free single particle energy is defined by
\begin{align}
 \epsilon^{(0)}_k = \frac{k^2}{2m}  .
\end{align}

 The integrated correlation function for the two-fermion  spin singlet state  is defined  in \cite{Guo:2023ecc,Guo:2025vgk}  by
\begin{equation}
C( t) =  \sum_{ k = \frac{2\pi n}{L}, n \in [0, 1, \cdots ] }  \langle 0 | \hat{ \mathcal{O} } (k) e^{- i \hat{H} t}   \hat{ \mathcal{O} }^\dag (k)  | 0\rangle, \label{eq:ctdef}
\end{equation}
where the sum  over   discrete momenta $k$  is folded up, so  that  only zero and positive momenta modes are   included.  The  creation operators of the two-fermion spin singlet mode is defined by
\begin{equation}
 \hat{ \mathcal{O} }^\dag (k)  =   \frac{1}{2 \sqrt{\sigma_{k}}}  \left (  \hat{a}^\dag_{ k, \uparrow }   \hat{a}^\dag_{ -k, \downarrow  } -  \hat{a}^\dag_{ k, \downarrow }   \hat{a}^\dag_{  -k , \uparrow  }    \right )   ,   \label{eq:Okdef}
\end{equation}
where   $ 1/\sqrt{\sigma_{k}} $ is the symmetry normalization factor for two-fermion spin singlet states as the result of folding up the momenta modes:
\begin{equation}
   \sigma_{k} = \begin{cases}  1, & k =0, \\  \frac{1}{2} , & k \neq 0 . \end{cases} \label{eq:sigmafactor}
\end{equation}
The relation between the integrated correlation function $C(t)$ in  Eq.(\ref{eq:ctdef})  and the two-fermion  scattering phase shift,  $ \delta(\epsilon) $, has been established through a weighted integral, see e.g. Refs.~\cite{Guo:2023ecc,Guo:2025vgk},
\begin{align}
& \triangle C(t)  =C(t)  - C_0 (t)  \nonumber \\
&  \stackrel{L \rightarrow \infty}{\rightarrow} \Theta(-V_0)  \left ( e^{- i \epsilon_B t }-1 \right )   +  \frac{it}{\pi}  \int_0^\infty d \epsilon \phi (\epsilon) e^{-i \epsilon t}   ,  \label{eq:dctscattphase}
\end{align}
where $C_0 (t)$ is the integrated correlation function for non-interacting two-fermion systems  obtained by turning off  the interaction term in Eq.(\ref{eq:Hdef}).  The extra term, $e^{- i \epsilon_B t }-1$, accounts for the  bound state contribution for an attractive potential with $V_0 <0$.

The infinite volume limit of  the lattice model in Eq.(\ref{eq:Hdef}) is exactly solvable  \cite{Guo:2023ecc,Guo:2025vgk},  by projecting the many-body Hamiltonian in Eq.(\ref{eq:Hdef})  into the two-fermion spin singlet  sub-Fock space in the center of mass frame, the infinite volume limit of  the model Hamiltonian in Eq.(\ref{eq:Hdef})  is equivalent to 
\begin{equation}
\hat{H}^{(2f, \infty)} = - \frac{1}{2\mu} \frac{d^2}{d r^2} + V_0 \delta(r).
\end{equation}
where    $\mu = \frac{m}{2}$  is  the reduced mass of two identical fermions, and $r$ is   the relative coordinate.
The exact solution  for the infinite volume scattering phase shift with a contact interaction  is given by
\begin{equation}
\phi (\epsilon)  = \cot^{-1} \left ( - \frac{\sqrt{2\mu \epsilon}}{\mu V_0}  \right ), \label{eq:phaseinf}
\end{equation}
and  the bound state energy is 
\begin{equation}
\epsilon_B = - \frac{1}{2} \mu V_0^2 .
\end{equation}
Hence  the analytic expression  for the infinite volume limit of $ \triangle C(t) $ in Eq.(\ref{eq:dctscattphase}) can be obtained  \cite{Guo:2023ecc,Guo:2025vgk},
\begin{equation}
 \triangle C(t)     \stackrel{L \rightarrow \infty}{\rightarrow}     \frac{1}{2}  \mbox{erfc} (\mu V_0 \sqrt{\frac{it}{2\mu}}) e^{(\mu V_0)^2 \frac{it}{2\mu}}  - \frac{1}{2}.  \label{eq:dCtinfV}
\end{equation}

\begin{figure}[h]
\frame{\includegraphics[width=.99\textwidth]{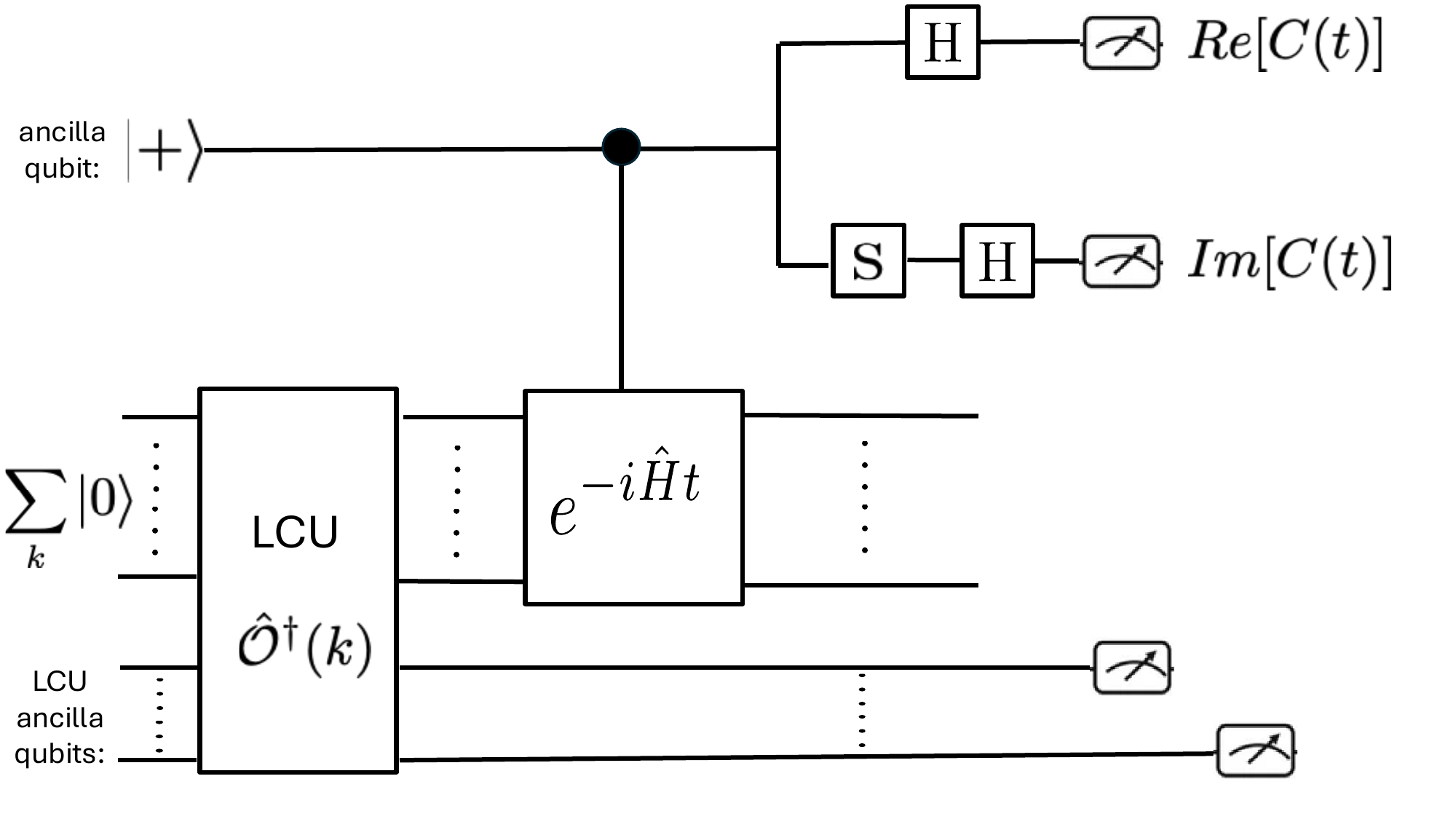}}
\caption{ Quantum circuit for computing the integrated correlation function $  C(t)$ in  Eq.(\ref{eq:ctdef}). }
\label{FIG:ctQC}
\end{figure}

\subsection{Bound state and scattering phase shift} 

To simulate the dynamics of  the fermion field theory model on quantum computers,   the second  quantized form of the Hamiltonian in Eq.(\ref{eq:Hsqtdef})   must   be mapped onto qubits using  encoding methods, such as the Jordan-Wigner transformation, see e.g.  Refs.~\cite{PhysRevA.64.022319,PhysRevA.65.042323,JordanWigner}. The spin singlet two-fermion correlation function $C(t)$ defined in Eq.(\ref{eq:ctdef}) can be computed  using the Hadamard test algorithm, see  Fig.~\ref{FIG:ctQC}.  The spin singlet two-fermion creation operators $ \hat{ \mathcal{O} }^\dag (k) $ in Eq.(\ref{eq:Okdef}) are not unitary operators in general, and must be inserted into the quantum circuit via block encoding algorithms, such as the Linear Combination of Unitaries (LCU) \cite{Childs:2012gwh}.  The quantum simulations even for  the simple model   in Eq.(\ref{eq:Hsqtdef}) require at least hundreds of  error corrected high fidelity logical qubits and at least tens of thousands of Trotter steps, which is unfortunately not feasible on  current quantum hardware. Even without including the ancillary qubits that are required for the block encoding of  $ \hat{ \mathcal{O} }^\dag (k) $'s by the  LCU algorithm, the number of qubits for encoding the  Hamiltonian alone  scales as $4 N$, where $N$ is related to the discrete momentum cutoff  by $k_{cut} = 2\pi N /L$. Typically, a ratio of $N/L \sim 10 $ is needed to yield a reasonable numerical result. In addition to the width of the quantum circuit,  its depth in the real-time quantum simulation of $ C(t)$ scales as $N^2$. As will be discussed in detail in Sec.~\ref{sec:boundstatesinglechannel} and \ref{sec:phaseshiftsinglechannel}, the bound state and scattering phase shifts are computed via a smeared Fourier transform of $\triangle C(t)$. The resolution of the $t$-integration  in Fourier transform scales as $L^2/N^2$, see Eq.(\ref{eq:dtscaleN}). Hence the number of Trotter steps that are required  for the Fourier transform integration scale as $N^2 \sim 100 L^2$.

 For the purpose of discussion,  the quantum simulation data of $C(t)$ are generated on classical computers by computing
 \begin{equation}
 C(t) = \sum_{ k = \frac{2\pi n}{L}, n \in [0, N ] }  \langle k |  e^{- i  \hat{H}^{(2f, L)} t } | k  \rangle  ,  \label{eq:Ct2f}
 \end{equation}  
 where $N$ is     the momentum cutoff factor, and  the matrix elements of the projected Hamiltonian  into the spin singlet two-fermion sub-Fock space in finite volume are 
\begin{equation}
 \langle k' |  \hat{H}^{(2f, L)}  | k  \rangle   = \delta_{k, k'}    \frac{k^2}{2\mu}   + \frac{V_0}{\sqrt{ \sigma_k \sigma_{k'}} L} . \label{eq:H2fdef}
\end{equation}
The symmetry factor $\sigma_k$ is defined in Eq.(\ref{eq:sigmafactor}).
The $C_0 (t)$ is determined by the non-interacting eigenenergies,
 \begin{equation}
 C_0(t) = \sum_{ k = \frac{2\pi n}{L}, n \in [0, N] }   e^{- i  \epsilon^{(0)}_k   t} . \label{eq:C0t2f}
 \end{equation}  
The bound state energy and scattering phase shift are extracted   using synthetic quantum simulation data of $\triangle C(t)$ in this work. The discussion of extraction of bound state peak and scattering phase shift are presented in Sec.~\ref{sec:boundstatesinglechannel} and Sec.~\ref{sec:phaseshiftsinglechannel} respectively.

\subsubsection{Bound state peak}\label{sec:boundstatesinglechannel}
We begin with a discussion of the bound state peak below the two-fermion threshold in this subsection.
The bound state energy and scattering phase shift in principle can be obtained by solving  the inverse Fourier transform relation in Eq.(\ref{eq:dctscattphase}). However, in finite volume, the integrated correlation functions $C(t)$ and $C_0 (t)$ are highly oscillating functions due to  plane wave basis expansion of dynamics, see e.g. Fig.~2 in \cite{Guo:2025vgk}. To smooth out the oscillating behavior and the sharp peak of the bound state contribution in energy frequency space, in the extraction of bound state peak,  we   use a  Fourier transform smeared by a  Gaussian distribution,
\begin{equation}
S_\eta (E) = 2 \int_{0}^\infty d t  \left (  \frac{\eta }{ \sqrt{ 2 \pi}}  e^{- \frac{\eta^2 t^2}{2}}  \right )  Re \left [ e^{i Et }   \triangle C(t)   \right ] , \label{eq:Setadef}
\end{equation}
where $\eta$ is the inverse of the standard deviation of the normal distribution and will serve as a free parameter in the numerical analysis.  Hence the dominant contribution for $E <0 $ comes from the bound state term in Eq.(\ref{eq:dctscattphase}),
\begin{equation}
S_\eta (E)   =  e^{- \frac{ \left  (E -  \epsilon_B^{(L,N)}  \right )^2 }{2 \eta^2} }   - e^{- \frac{E^2 }{2 \eta^2} }  + \cdots,
\end{equation}
where $ \epsilon_B^{(L, N)}$  is the bound state energy solution, which depends on both the volume and the momentum cutoff factor $N$. We also define  an  effective mass 
 \begin{equation}
 \epsilon_{\mbox{eff}}(E) =  \eta^2 \frac{d}{d E} \ln \left [  e^{ \frac{E^2 }{2 \eta^2} } S_\eta (E)   \right ]   , \label{eq:effmassdef}
 \end{equation}
 the bound state level  can thus be read off  by fitting the plateau in the $E$ dependent effective mass  $ \epsilon_{\mbox{eff}} (E)$.

\begin{figure}
\includegraphics[width=0.999\textwidth]{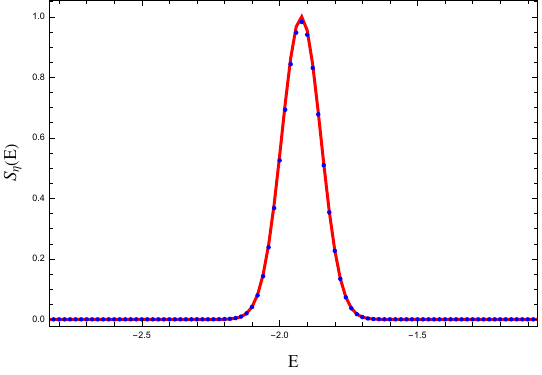}
\includegraphics[width=0.999\textwidth]{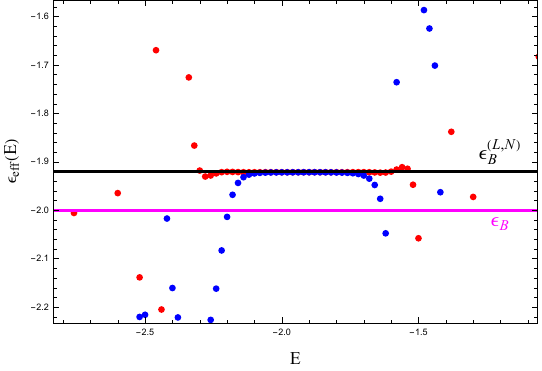}
\caption{Demo plots of   $S_\eta (E)$ (upper panel) and the effective mass $ \epsilon_{\mbox{eff}}(E)$ (lower panel) as functions of $E$, which are defined in Eq.(\ref{eq:Setadef}) and Eq.(\ref{eq:effmassdef}) respectively.  The infinite volume bound state value $\epsilon_B=-2$ (solid purple)  and the    finite volume bound state value  $\epsilon^{(L,N)}_B=-1.921$ (solid black) are also plotted as  references.  The parameters are taken as:   $\mu=1 $, $V_0 = -2$, $L=20$ and  $ \eta=0.1$. The momentum cutoff factor is set at $N=200$.    The blue dots are generated by assigning 2\% random errors  to the $\triangle C(t)$ synthetic data.
}\label{Fig:SFetaEplots}
\end{figure}

 The demo plots of  $S_\eta (E)$  and the effective mass $ \epsilon_{\mbox{eff}}(E)$ are plotted in Fig.~\ref{Fig:SFetaEplots}.   The model parameters used in Fig.~\ref{Fig:SFetaEplots} are: $\mu=1 $, $V_0 = -2$, $L=20$,  $ \eta=0.1$, and the momentum cutoff factor is   $N=200$.  The synthetic data of $\triangle C(t)$ are generated using  Eqs.(\ref{eq:Ct2f}-\ref{eq:C0t2f}), which is both  $L$   and momentum cutoff factor $N$ dependent. We also  added $2\%$ random errors  to the synthetic data of $\triangle C(t)$ to explore how the bound state signal  is impacted by noisy data.   The numerical integration in Eq.(\ref{eq:Setadef}) is carried out by replacing $\int_0^\infty d t $ with the sum of $ \triangle t \sum_{i =1}^{N_t}$,   where the width of the uniformly divided subintervals  $\triangle t $ and  the number of  subintervals $N_t$ are set to $ \triangle t =0.01$ and $N_t=4000$ respectively. The bound state peak near $\epsilon_B=-2$  and  the bound state plateau are clearly visible in $S_\eta (E)$ (upper panel) and the effective mass $ \epsilon_{\mbox{eff}}(E)$ (lower panel) plots respectively.  Both ends of the plateau  are indeed affected by polluted synthetic data with random noise, but the position of the plateau is not shifted, so the bound state value remains the same. The extracted finite volume and momentum cutoff dependent  bound state value at $L=20$ and $N=200$ is $\epsilon^{(L, N)}_B=-1.921$, which is consistent with   the exact solution by diagonalizing the Hamiltonian matrix at $\epsilon^{(L, N)}_B=-1.921$.

\begin{figure}
\includegraphics[width=0.999\textwidth]{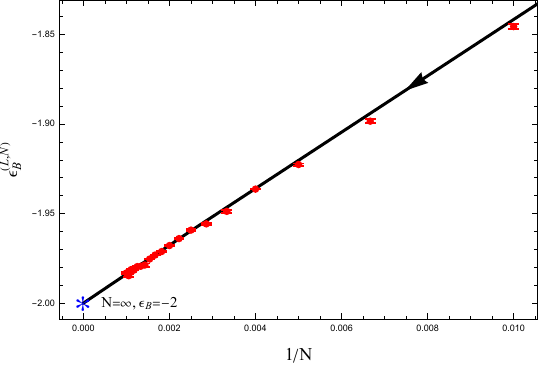}
\caption{Demo plot of the   momentum cutoff $1/N$ dependence  of the  extracted bound state energy $\epsilon^{(L, N)}_B $'s (red dots) with fixed $L=20$ and $\eta=0.1$. The $N$ value varies between $100$ and $1000$, and the $\triangle t$ value in the  $t$-integration in  Eq.(\ref{eq:Setadef}) is adjusted according to $\triangle t \sim  \frac{ \mu L^2}{ \pi N^2} $. The error in $\epsilon^{(L, N)}_B $ is computed  as the  absolute value of $1$ minus the ratio of the extracted $\epsilon^{(L, N)}_B $ by fitting the plateau vs. exact solution by diagonalizing the cutoff dependent Hamiltonian matrix. The solid black curve is plotted according to Eq.(\ref{eq:EbLNdepend}).  The arrow indicates increasing $N$ direction.
}\label{Fig:EbNplot}
\end{figure}

Using the momentum cutoff dependent quantization condition, see e.g. Refs.~\cite{Guo:2019hih,Guo:2020ikh},
\begin{equation}
\frac{1}{V_0} = \frac{1}{L} \sum_{k = \frac{2\pi n}{L}, n \in [-N, N]} \frac{1}{E - \frac{k^2}{2\mu}} \stackrel{N \rightarrow \infty}{\rightarrow}      \frac{ \mu \cot \left( \frac{  \sqrt{2\mu E} L}{2}  \right ) }{\sqrt{2\mu E}} , 
\end{equation} 
the finite volume and the momentum cutoff dependent bound state energy value is approximated by
\begin{equation}
\epsilon^{(L, N)}_B \simeq     \epsilon_B \left ( 1 -    \frac{\mu |V_0| L }{ \pi^2 N}  \right )^2 . \label{eq:EbLNdepend}
\end{equation}
For   $L=20$ and $N=200$, Eq.(\ref{eq:EbLNdepend})  again yields $\epsilon^{(L, N)}_B  \simeq - 1.92$ that matches the extracted data in Fig.~\ref{Fig:SFetaEplots}.  When the momentum cutoff factor $N$ is increased, the fluctuations and oscillations in $\triangle C(t)$ become more severe, and resolution in the $t$-integration in  Eq.(\ref{eq:Setadef}) must be increased  accordingly at the scale of
\begin{equation}
\triangle t \sim  \frac{ \mu L^2}{ \pi N^2} . \label{eq:dtscaleN}
\end{equation}
 With a fixed $t_{cut} $, the number of subintervals $N_t$ in the $t$-integration hence scales as $N^2$, and the required computation could become costly and overwhelming  very quickly. The best way to reduce the cost may be to compute the finite volume and momentum cutoff dependent $\epsilon^{(L, N)}_B $'s for multiple $N$'s and then extrapolate the data to $N \rightarrow \infty$. The demo plot of $1/N$ dependence in $\epsilon^{(L, N)}_B $  is shown in Fig.~\ref{Fig:EbNplot}. The extracted  $\epsilon^{(L, N)}_B $'s with $N \in [100,1000] $ indeed follow the curve that is described  by Eq.(\ref{eq:EbLNdepend}). The extrapolation of the  curve  to $N \rightarrow \infty$ approaches $\epsilon_B = -2$ as anticipated.

The stability and precision of extracting $\epsilon^{(L, N)}_B $ from the plateau of the effective mass $ \epsilon_{\mbox{eff}}(E)$  can be further improved by making $\eta$ energy $E$ dependent. Overall, the numerics suggest that  extracting the bound state energy level from the strong signal of the bound state peak  depends relatively weakly on the choice of $\eta$ values.  The situation is  worse when extracting the phase shift, the details on how to  choose energy dependent  $\eta$ values  are discussed in  Sec.~\ref{sec:phaseshiftsinglechannel}.

 \begin{figure}
\includegraphics[width=0.999\textwidth]{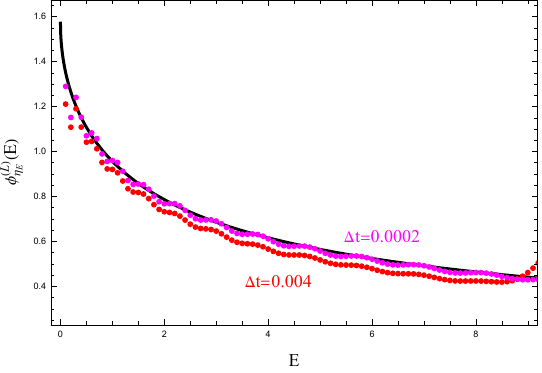}
\includegraphics[width=0.999\textwidth]{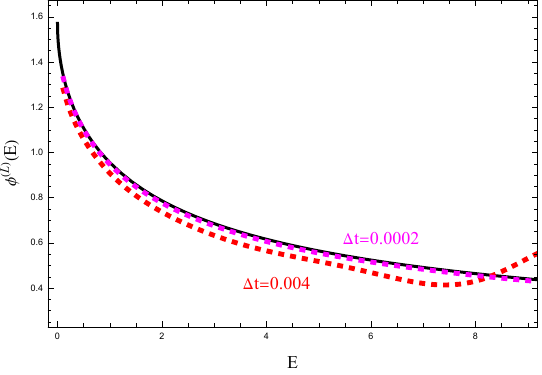}
\caption{Demo plots of   $\phi^{(L)}_{\eta_E} (E)$ (colored dots in upper panel)  vs. the  exact solution of the phase shift (solid black) in Eq.(\ref{eq:phaseinf}).   The  finite volume bound state value  $\epsilon^{(L,N)}_B=-1.921$   is used as input to extract $\phi^{(L)}_{\eta_E} (E)$.  The  integrations in extracting   $\phi^{(L)}_{\eta_E} (E)$ by using Eq.(\ref{eq:phaseetadef})  are computed with two different $\triangle t$'s:  $\triangle t = 0.004$  (red dots) and  $\triangle t = 0.0002$  (purple dots) with a  fixed $t_{cut} = 20$.  The $c$ value in $\eta_E$ is varied in the range of  $[0.48, 0.52]$,   the rest of the parameters are the same  as in Fig.~\ref{Fig:SFetaEplots}.   The results of  $\phi^{(L)}  (E)$ obtained by applying the Tikhonov unfolding method  to reduce the $\eta_E$ dependence are plotted in the lower panel,  where  the cutoff in the sum  over   $\epsilon_i $ in   Eq.(\ref{eq:Tikhonov})  is fixed at $\epsilon_{cut} = 30$.  An integration spacing of $\triangle \epsilon = 0.1$ and  12 unfolding iterations are used in the numerics. The $\triangle C(t)$ synthetic data used in extracting  $\phi^{(L)}_{\eta_E} (E)$  are again generated with 2\% random errors. 
}\label{Fig:phaseplot}
\end{figure}

\subsubsection{Scattering phase shift}\label{sec:phaseshiftsinglechannel}
The scattering phase shift can  also  be extracted from Eq.(\ref{eq:dctscattphase})  by   using  smeared Fourier transform, 
\begin{align}
& \phi^{(L)}_\eta (E) =  \int_{0}^\infty d t   e^{- \frac{\eta^2 t^2}{2}} \nonumber \\
& \times   Im \left [ e^{i Et }  \frac{ \triangle C(t) -  \Theta(-V_0)  \left ( e^{- i \epsilon_B t }-1 \right )  }{t}  \right ] . \label{eq:phaseetadef}
\end{align}
The phase shift without smearing in finite volume is related to the number of  energy states by, see e.g. Refs.~\cite{PhysRev.103.1565,PhysRevA.54.4022,Guo:2023ecc},
\begin{equation}
\phi^{(L)}_{\eta \rightarrow 0} (E)  = \pi \int_{-\infty}^\infty  \left [  N(\epsilon) - N_0 (\epsilon) \right ]\delta(E - \epsilon)  d \epsilon , \label{eq:phiLdef}
\end{equation}
where    $N(E)$ counts the number of eigenvalues below $E$,
\begin{equation}
 N(E) = \sum_n \Theta(E - \epsilon_n).
\end{equation}
The $N_0 (E)$ is defined in the similar way for non-interacting system.   The smearing replaces the $\delta$-function in  Eq.(\ref{eq:phiLdef}) with a  Gaussian distribution, so the staircase in finite volume phase shift is smoothed out. The level spacing  of staircase in Eq.(\ref{eq:phiLdef}) is $E$ dependent, hence   in the smearing function,  the $E$ dependent $\eta_E$ is used in this work:
\begin{equation}
\eta_E = c \triangle E, \label{eq:etaEdef}
\end{equation}
where $\triangle E = \frac{2\pi k}{\mu L}$ is the level spacing, and $c\sim 1$ is  an independent parameter   to make sure that  the size of the smearing is comparable  to the size of level spacing  of the staircase in Eq.(\ref{eq:phiLdef}).

A demo plot of the  extracted  $\phi^{(L)}_{\eta_E} (E)$ is given in Fig.~\ref{Fig:phaseplot}, where we used the finite volume bound state value  $\epsilon^{(L,N)}_B=-1.921$  extracted in Fig.~\ref{Fig:SFetaEplots} as the input to compute the phase shift. The $c$ in energy dependent $\eta_E$ is varied in the range of  $[0.48, 0.52]$.  The integral in Eq.(\ref{eq:phaseetadef}) is again replaced by a plain sum: $\triangle t \sum_{i }$ with $t_{cut}$ fixed at $t_{cut}=20$.  Due to the fact that  $ \triangle C( 0) =0$,   the ratio  $ \triangle C(t)/t $ in integrand  at the limit of $t \rightarrow 0$ is $0/0$ type.  This must be handled carefully in numerical integration, which yields an extra term in numerical integration in computation of    the phase shift: 
\begin{equation}
 \phi^{(L)}_\eta (E) =  \frac{1}{2} \triangle t  F_E(0) + \triangle t     \sum_{i =1}^{N_t}   F_E( i  \triangle t )  ,
\end{equation}
where  
\begin{equation}
F_E(   t  )  =  e^{- \frac{\eta^2 t^2}{2}}   Im \left [ e^{i Et }  \frac{ \triangle C(t) -  \Theta(-V_0)  \left ( e^{- i \epsilon_B t  }-1 \right )  }{t }  \right ] .
\end{equation}
The  $F_E(0)  $ is in fact a constant factor that doesn't depend on $E$,  which can be understood by   expanding $C(t)  $ using Eq.(\ref{eq:Ct2f}) at $t \sim 0$:
\begin{equation}
F_E(0)  = - Tr \left [ \hat{H}^{(2f,L)} - \hat{H}^{(2f,L)}_0 \right ]  = F(0).
\end{equation}
From now on, we will drop $E$ index in $F_E (0)$.  
The phase shift   vanishes  below threshold 
\begin{equation}
 \phi^{(L)}_\eta (E < 0) =0,
 \end{equation}
hence the constant $F(0)$ is computed by  
 \begin{equation}
   F(0) = -2     \sum_{i =1}^{N_t}   F_{E <0 } ( i  \triangle t )  ,
\end{equation}
where  $E $ is chosen  to be a value  below the threshold and away from the bound state peak.  Numerically, $F(0)$ is computed by averaging over a number of $E$'s below threshold. As shown in Fig.~\ref{Fig:phaseplot}, the extracted $\phi^{(L)}_\eta (E)$ depends heavily on  the precision   of  integrations. The extracted phase shifts near the threshold are  noisier due to the cutoff in the $t$-integration. The   $\eta_E$ ($c$ parameter in Eq.(\ref{eq:etaEdef})) is  tuned to be as small as possible, so that the extracted data is  not   overwhelmed by fluctuations and oscillations.

The  $\eta_E$ dependence in the extracted phase shift   can be further improved by data unfolding methods, such as Tikhonov's data unfolding method in \cite{Tikhonov:1963,Schmitt:2012kp}. The central idea of data unfolding is to use extracted $\phi^{(L)}_{\eta_E  } (E) $ as input to solve  an inverse problem by unfolding iterations to reduce $\eta_E$ dependence, see technical details in \cite{Schmitt:2012kp}:
\begin{equation}
\phi^{(L)}_{\eta_E } (E) = \triangle \epsilon \sum_{ i} \frac{1}{\sqrt{2\pi} \eta_E } e^{-  \frac{ (\epsilon_i - E)^2}{2 \eta_E^2}} \phi^{(L)}  ( \epsilon_i )  , \label{eq:Tikhonov}
\end{equation}
where $\phi^{(L)}  ( \epsilon_i )$ are the solutions of the  data unfolding iterations.
A short summary of Tikhonov's data unfolding method  is also offered in Appendix \ref{sec:Tikhonovunfolding}.
The results of  $\phi^{(L)}  (E)$  obtained by applying the Tikhonov data unfolding method to reduce the $\eta_E$ dependence are plotted in the lower panel  of Fig.~\ref{Fig:phaseplot}. The fluctuations and oscillations in the   raw $\phi^{(L)}_{\eta_E} (E)$ data indeed are smoothed out, especially, the near-threshold behavior is drastically improved with the Tikhonov data unfolding method. However, the gap between  $\phi^{(L)}  (E)$ and its infinite volume limit solution is not improved by the Tikhonov data unfolding method, and it  still depends on the precision   of the $t$-integration in Eq.(\ref{eq:phaseetadef}). The momentum cutoff factor $N$ in the Hamiltonian matrix is fixed at $N=200$ for both   $\triangle t = 0.004$  and  $\triangle t = 0.0002$. The numerics suggest  that the momentum cutoff  dependence in  the phase shift   is weak.

We also observed that  the extracted phase shift depends   weakly on the random noise in the  $\triangle C(t)$ data.   A possible explanation  is that the phase shift  is  an integral over energy of the density of states \cite{PhysRev.103.1565,PhysRevA.54.4022,Guo:2023ecc}.  Independent random errors in the   $\triangle C(t)$ data become white noise in the density of states.  The integration over $t$ in the computation of the phase shift in Eq.(\ref{eq:phaseetadef})  averages the white noise, and   ultimately  builds up variance in   $\phi^{(L)}_{\eta_E} (E)$  at only a fraction of the per-sample noise.

\section{Resonance effect}\label{sec:resonances}
To simulate the resonance effect, we extend  the single channel fermion model presented in Sec.~\ref{sec:boundstates} into a coupled-channel model with two species of fermions coupled together in this section.  The spin singlet  channel-2 two-fermion  has a higher   threshold than  channel-1.  The coupling strength in channel-2 is chosen to be attractive so that a channel-2 two-fermion bound state is located   between the two thresholds, and the coupling with the channel-1 two-fermion turns the bound state into a channel-1 resonance. Using the synthetic  quantum simulation data of $\triangle C(t)$,  the resonance peak in the coupled-channel phase shift can be extracted.

\subsection{A coupled-channel model setup}
The resonance can be simulated by expanding field theory model in Eq.(\ref{eq:Hdef}) into a coupled channel model, 
\begin{align}
\hat{H} &= \sum_{i =1,2} \sum_{\sigma = \uparrow, \downarrow } \int_{-\frac{L}{2}}^{\frac{L}{2}} d x \hat{\psi}^\dag_{i, \sigma} (x) \left ( - \frac{1}{2m_i } \frac{d^2}{d x^2 } + \delta_i   \right ) \hat{\psi}_{i, \sigma} (x)   \nonumber \\
&  + \sum_{i =1,2}  V_i \int_{-\frac{L}{2}}^{\frac{L}{2}} d x    \hat{\psi}^\dag_{i, \uparrow} (x) \hat{\psi}^\dag_{i, \downarrow} (x)  \hat{\psi}_{i , \downarrow} (x) \hat{\psi}_{i, \uparrow} (x) \nonumber \\
&  + g  \int_{-\frac{L}{2}}^{\frac{L}{2}} d x    \hat{\psi}^\dag_{1, \uparrow} (x) \hat{\psi}^\dag_{2, \downarrow} (x)  \hat{\psi}_{2 , \downarrow} (x) \hat{\psi}_{1, \uparrow} (x) , \label{eq:Hcoupleddef}
\end{align}
where an extra index $i$ is added  to the field operator $\hat{\psi}_{i, \sigma}$  to describe the flavor of the fermion species.   $m_i$ and $\delta_i$ are the mass and threshold factors for channel-$i$ fermions, and $V_i$ and $g$ are the coupling strengths for scattering within the $i$-th channel and cross channels respectively.  By choosing an attractive potential in channel-2 and a  repulsive potential in channel-1 (the threshold of channel-1 is lower than the threshold of channel-2),  the model can be tuned to generate a resonance   in channel-1 below the channel-2 threshold via the coupling mechanism of the channel-2 bound state with the channel-1 continuum spectra.

As shown in Refs.~\cite{Guo:2024bar,Guo:2024pvt}, the integrated correlation functions in a coupled-channel system  are related to the phase shifts by
\begin{align}
& \triangle C(t)  = \sum_{i=1,2} \left [ C^{(i)}(t)  - C^{(i)}_0 (t)  \right ] \nonumber \\
&  \stackrel{L \rightarrow \infty}{\rightarrow}   \frac{it}{\pi}  \left [  \int_{2 \delta_1}^\infty d \epsilon \phi_1 (\epsilon) +  \int_{2 \delta_2}^\infty d \epsilon \phi_2 (\epsilon)  \right ] e^{-i \epsilon t}   ,  \label{eq:dctscattphasecoupled}
\end{align}
where $C^{(i)}(t) $ stands for the integrated correlation function for the $i$-th channel and is defined in Eq.(\ref{eq:ctdef}), and $\phi_i (E)$'s are the phase shifts in the $i$-th channel with a threshold at $E = 2 \delta_i$.

By projecting the many-body Hamiltonian in Eq.(\ref{eq:Hcoupleddef})  into the two-fermion spin singlet  sub-Fock space in the center of mass frame,  the infinite volume limit of the coupled-channel lattice model    is equivalent to 
\begin{align}
& \hat{H}^{(2f, \infty)}  \nonumber \\
& = \begin{bmatrix} 2 \delta_1 - \frac{1}{2\mu_1} \frac{d^2}{d r^2} + V_1 \delta(r)  & g \delta(r)  \\  g \delta(r)  &    2 \delta_2 - \frac{1}{2\mu_2} \frac{d^2}{d r^2} + V_2 \delta(r)   \end{bmatrix} , \label{eq:H2fcoupleddef}
\end{align}
where    $\mu_i = \frac{m_i}{2}$ is the reduced mass in the $i$-th channel. The exact solutions of the $T$-matrix  are given in Eq.(29) and Eq.(55) in \cite{Guo:2024pvt}.  The total phase  shift of the two channels can be computed by
 \begin{equation}
 \phi(E)  =  \phi_1(E) +   \phi_2 (E) =  \arg \left [  \det [T (E)]    \right ] ,   \label{eq:resonancephasedef}
 \end{equation}
 where the determinant of the $T$-matrix is given by
  \begin{equation}
 \det [T (E)]   = \frac{\frac{k_1}{\mu_1 }\frac{k_2}{\mu_2} }{(\frac{k_1}{\mu_1 } + i V_1)  (\frac{k_2}{\mu_2 } + i V_2) + g^2 }     \label{eq:detTddef}
 \end{equation}
 and $k_i = \sqrt{ 2 \mu_i ( E -  2 \delta_i) } $.

\subsection{Resonance peak in scattering phase shift} 
The synthetic  quantum simulation   data   $C(t)$   are again  generated on classical computers by computing
 \begin{equation}
 C(t) =  Tr\left[   e^{- i  \hat{H}^{(2f, L)} t }   \right ] .  \label{eq:Ct2fcoupled}
 \end{equation}  
  The coupled-channel Hamiltonian matrix in finite volume is defined by
\begin{align}
&   \hat{H}^{(2f, L)}_{n, n'}   \nonumber \\
&=    \begin{bmatrix}  \delta_{n, n'}  \epsilon^{(0)}_{1} (n)  + \frac{V_1}{\sqrt{ \sigma_{n} \sigma_{n'}} L}  & \frac{g}{\sqrt{ \sigma_{n} \sigma_{n'}} L}  \\  \frac{g}{\sqrt{ \sigma_{n} \sigma_{n'}} L}  & \delta_{n, n'}    \epsilon^{(0)}_{2} (n)    + \frac{V_2}{\sqrt{ \sigma_{n} \sigma_{n'}} L}    \end{bmatrix} , \label{eq:H2fcoupleddef}
\end{align}
where   $(n, n') \in [0, N]$ with $N$ serving as the momentum cutoff factor, and 
\begin{equation}
\epsilon^{(0)}_{i} (n) =2 \delta_i +  \frac{1}{2\mu_i}  \left ( \frac{2\pi n}{L} \right )^2 
\end{equation}
is the $i$-th channel free energy of two-fermions.
The $C_0 (t)$ is  again computed   from the non-interacting eigenenergies,
 \begin{equation}
 C_0(t) = \sum_{   n \in [0, N] } \left [   e^{- i  \epsilon^{(0)}_{1} (n)   t}  +    e^{- i  \epsilon^{(0)}_{2} (n)   t}  \right ] . \label{eq:C0t2fcoupled}
 \end{equation}

 \begin{figure}
\includegraphics[width=0.999\textwidth]{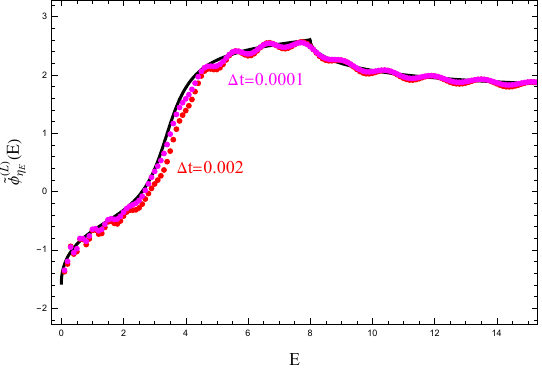}
\includegraphics[width=0.999\textwidth]{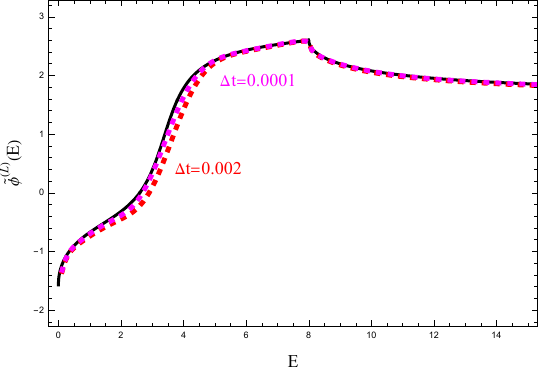}
\caption{Demo plots of   $\widetilde{\phi}^{(L)}_{\eta_E} (E)$ (colored dots in upper panel)  vs. the  exact  infinite volume solution of   $\widetilde{\phi} (E)$  (solid black) in Eqs.(\ref{eq:resonancephasedef}-\ref{eq:detTddef}).     The  integrations in extracting   $\widetilde{\phi}^{(L)}_{\eta_E} (E)$ by using Eq.(\ref{eq:phasecoupleddef})  are computed with two different $\triangle t$'s:  $\triangle t = 0.002$  (red dots) and  $\triangle t = 0.0001$  (purple dots) with  a  fixed $t_{cut} = 20$.  The $c$ value in $\eta_E$ is set to $c =0.33$,   the rest  of the parameters are   $\mu_1 = \mu_2=1 $, $\delta_1 =0$,  $\delta_2 =4$,  $V_1 = 2.1$, $V_2 = -2.0$, $g=0.9$,  and $L=20$.    The momentum cutoff factor is   set at $N=200$ for $\triangle t = 0.002$ and $N=600$ for $\triangle t = 0.0001$ respectively.  The results of  $\widetilde{\phi}^{(L)}  (E)$ obtained by applying the    Tikhonov unfolding method   are plotted in the lower panel (dashed black) against the raw $\phi^{(L)}_{\eta_E} (E)$ data (colored dots), where  the cutoff in the sum  over   $\epsilon_i $ in   Eq.(\ref{eq:Tikhonov})  is fixed at $\epsilon_{cut} = 30$.  An integration spacing $\triangle \epsilon = 0.1$ and  12 unfolding iterations are used in the numerics. The $\triangle C(t)$ synthetic data   are again generated with 2\% random noise. 
}\label{Fig:resonanceplot}
\end{figure}

Similar to the   single channel cases, the total phase shift of the two channels can be extracted from the synthetic  quantum simulation   data   $C(t)$ with 2\% random noise. The  total phase shift  $ \phi(E)  $ in the $1+1$D coupled channel has a jump at the second channel threshold and must be separated out in the numerical analysis,
\begin{equation}
 \phi(E)   =  \widetilde{\phi}(E)   - \frac{\pi}{2} \Theta (E - 2 \delta_2) ,
\end{equation}
where  $ \widetilde{\phi}(E)$ is a continuous function across the threshold. 
The jump at the threshold is a distinct feature in $1+1$D contact potential models, the root cause is that the phase shift in the $i$-th channel   doesn't vanish  at the  threshold \cite{Guo:2024pvt}:
\begin{equation}
 \phi_i ( E)   \stackrel{E \rightarrow  2 \delta_i }{\rightarrow} - \frac{\pi}{2} .
\end{equation} 
 The  finite volume and $\eta_E$ dependent  continuous phase $ \widetilde{\phi}^{(L)}_{\eta_E} (E)$  thus can be computed from  $\triangle C(t)$  by
\begin{align}
\widetilde{ \phi}^{(L)}_{\eta_E}  (E) &  =  \int_{0}^\infty d t   e^{- \frac{\eta_E^2 t^2}{2}}  Im \left [ e^{i Et }  \frac{ \triangle C(t)    }{t}  \right ] \nonumber \\
&  + \frac{\pi}{4} \mbox{erfc} \left ( -  \frac{E -2 \delta_2 }{\sqrt{2} \eta_E} \right )     . \label{eq:phasecoupleddef}
\end{align}
Similar to the single channel case, the same techniques described in Sec.~\ref{sec:phaseshiftsinglechannel} are used in the numerical computation of $\widetilde{ \phi}^{(L)}_{\eta_E}  (E) $.

 The demo plot of the  coupled-channel phase shift   $\widetilde{\phi}^{(L)}_{\eta_E} (E)$ is given in Fig.~\ref{Fig:resonanceplot}. The $c$ in energy dependent $\eta_E$ is set to $c=0.33$.  The coupled-channel parameters are tuned to $\mu_1 = \mu_2 =1$,    $\delta_1 =0$,  $\delta_2 =4$,  $V_1 = 2.1$, $V_2 = -2.0$, and $g=0.9$,  so that a resonance peak in channel-1 shows up near  $E \sim 3.5$. The size of the periodic box is fixed at $L=20$. Two   $\triangle t$'s are used in the $t$-integration in  Eq.(\ref{eq:phasecoupleddef}),  $\triangle t = 0.002$   and  $\triangle t = 0.0001$ with a fixed $t_{cut}=20$. The momentum cutoff factor $N$ in the Hamiltonian matrix is increased from $N=200$ for  $\triangle t = 0.002$  to $N=600$ for  $\triangle t = 0.0001$. As shown in Fig.~\ref{Fig:resonanceplot}, the extracted phase shift is indeed improved when $N$ is increased while $\triangle t$ is decreased from $0.002$ to $0.0001$ accordingly. We observed that the extracted phase shift can be further improved by increasing momentum cutoff factor $N$ and decreasing $\triangle t$. However, the cost and resolution required in the $t$-integration could   easily run out of control,  since   $\triangle t$ scales as  $1/N^2$, as shown in Eq.(\ref{eq:dtscaleN}).

\section{Summary and discussion}\label{sec:summary}

In summary, we studied the cost and  feasibility of extracting the bound state peak, the resonance effect and the scattering phase shift from the integrated correlation function approach in quantum simulations. A   contact interaction $1+1$D non-relativistic fermion field theory model is used in the discussion of the bound state effect. Then, the model is extended into a coupled channel system to simulate the resonance effect. The synthetic quantum simulation  $\triangle C(t)$ data with a built in $2\%$ random  noise are generated on classical computers by projecting the many-body dynamics into the spin singlet two-fermion sub-Fock space. 

We showed that the bound state peak, resonance peak and scattering phase shift can be extracted  reliably with good confidence from noisy synthetic real-time quantum simulation  $\triangle C(t)$ data via a smeared Fourier transform integral. The extracted scattering phase shift    shows weak dependence on the   random noise    in  $\triangle C(t)$ data. The primary reason  is that   the  $\triangle C(t)$ itself in real-time evolution is a highly oscillating function, and the integration over $t$ in the computation of the phase shift averages out the fluctuations and oscillations in the $\triangle C(t)$ data. Averaged random noise only builds up a variance in the phase shift at a fraction of the per-sample noise, and doesn't have a strong impact on scattering phase shift. 

The cost of extracting bound states, resonances and scattering phase shifts  with good precision is relatively high. Even with the simple model considered in this work, at least hundreds of high fidelity logical qubits are needed and tens of thousands of Trotter steps are required in the Fourier transform integral. The width of the quantum circuit scales as $N $, where $N$ is related to the momentum cutoff by $k_{cut}=2\pi N/L$. The depth of the quantum circuit scales as $N^2 $.

\acknowledgments
 
This research is supported by the U.S. National Science Foundation under grant PHY-2418937, PHY-2531653, and by the U.S. Department of Energy under grant   DE-AC02-06CH11357.

\appendix

\section{Tikhonov's data unfolding method}\label{sec:Tikhonovunfolding}
We give a brief summary of Tikhonov's data unfolding method in this section. By computing $\phi^{(L)}_{\eta_E } (E) $ on a   grid of discrete $E_j$'s,  the Eq.(\ref{eq:Tikhonov}) can be recasted into a matrix equation
\begin{equation}
G X= y, 
\end{equation}
where the $y$ vector is a list of $\phi^{(L)}_{\eta_E } (E_j) $'s on a grid, and the $X$ vector is a list of $ \phi^{(L)}  ( \epsilon_i ) $'s, and the matrix element  of the  $G$ matrix is defined by
\begin{equation}
 G_{j i} =   \frac{\triangle \epsilon }{\sqrt{2\pi} \eta_{E_j} } e^{-  \frac{ (\epsilon_i - E_j )^2}{2 \eta_{E_j}^2}}  .
\end{equation}
The  $y$ vector is used as the data input at each unfolding iteration, and the task is to solve the $X$ vector by Tikhonov's data unfolding method \cite{Tikhonov:1963,Schmitt:2012kp}.

The basic  idea of Tikhonov's data unfolding method starts with expanding the $X$ vector in terms of known basis functions $ b_{i l} = b_l (\epsilon_i )$'s  referred to as "hat functions"
\begin{equation}
X_i  = \sum_l b_{i l}  x_l, \label{eq:Xexpansion}
 \end{equation}
 where $x_l$'s are the unknown expansion coefficients.  The Eq.(\ref{eq:Tikhonov}) now is given in terms of the coefficient vector $x$ by 
\begin{equation}
A x= y, 
\end{equation}
where $A = G b$. The matrix equation $Ax = y$ is thus solved by  minimizing the quantity:
\begin{equation}
J_\lambda [x]= \sum_j  \left [ \left ( Ax-y \right )_j^2 + \lambda \left( D x \right )_j^2 \right ],
\end{equation}
where the free parameter $\lambda $ must be scanned over a certain range for the minimization. The $D$ matrix is defined  by the derivative relation on $x_l$'s,
\begin{equation}
D x_l =  x_{l +1}-2x_l +x_{l-1}.
\end{equation}
For a fixed $\lambda$ value, expansion coefficients $x_l$'s are solved by the linear equation
\begin{equation}
\left ( A^T A + \lambda D^T D \right ) x = A^T y. 
\end{equation}
The minimization of $J_\lambda [x]$ is solved by iterations, and  then    the desired $X$ vector (a list of $ \phi^{(L)}  ( \epsilon_i ) $'s) is reconstructed by Eq.(\ref{eq:Xexpansion}). 

The  basis functions used in Sec.~\ref{sec:boundstates}  are
\begin{equation}
b_l (\epsilon_i) = \max \left  (0, 1- \frac{| q_i -  q_l |}{ \triangle q } \right ), \label{eq:hatfunctions}
\end{equation}
where $\triangle q$ is the width of  uniformly divided subintervals on the momentum grid: $q_i =  \sqrt{2 \mu \epsilon_i  } = i \triangle q $. In the coupled-channel analysis  in Sec.~\ref{sec:resonances},  on top of the $b_l (\epsilon_i) $ hat functions in Eq.(\ref{eq:hatfunctions}), two extra hat functions $b_\pm (\epsilon_i) $  that take into account the cusp effect at the second channel threshold are added  to the expansion of the $X$ vectors:
\begin{align}
b_+ (\epsilon_i) & =   \Theta ( \epsilon_i - 2 \delta_2  ) \sqrt{ \epsilon_i - 2 \delta_2  }, \nonumber \\
 b_- (\epsilon_i)  & =   \Theta (   2 \delta_2 -\epsilon_i  ) \sqrt{   2 \delta_2 -\epsilon_i   } .
\end{align}

\bibliography{ALL-REF.bib}

\end{document}